\documentclass{article}
\usepackage{graphicx} 
\usepackage[a4paper, total={6.5in, 9.5in}]{geometry}
\usepackage{multicol}
\usepackage{amsmath}
\usepackage{float}
\usepackage{subcaption}
\usepackage{mhchem}

\usepackage[style=ieee, url=false]{biblatex}
\usepackage{hyperref}
\hypersetup{
	colorlinks   = true,
	urlcolor     = blue,
	linkcolor    = blue,
	citecolor    = blue
}

\title{Photon-induced electron-detachment from negatively charged glass substrate at atmospheric pressure}
\author{R. E. Montero Franco, D. W. Harberts, L. J. M. Ruijs, M. van de Kerkhof, and S. Nijdam}

\begin{document}

\begin{center}
    \textbf{\huge{Photon-induced electron-detachment from negatively charged glass substrate at atmospheric pressure}}
    
    \noindent\makebox[\linewidth]{\rule{16.5cm}{1.5pt}}\\
    
    R. E. Montero Franco$^1$, D. W. Harberts$^2$, L. J. M. Ruijs$^2$, M. van de Kerkhof$^{1,2}$, and S. Nijdam$^1$\\

    $^1$Department of Applied Physics, Eindhoven University of Technology, Eindhoven, The Netherlands

    $^2$ ASML, Veldhoven, The Netherlands

\end{center}

\noindent\makebox[\linewidth]{\rule{16.5cm}{1.5pt}}\\

Photon-induced electron detachment (PIED) from dielectric surfaces has been widely discussed in plasma physics, yet direct studies at atmospheric pressure remain limited. Here, we present a proof-of-concept demonstration of PIED using a high-power light-emitting diode (LED) as a photon source. Commercial display glass was charged under dry atmospheric conditions with an X-ray ionizer, and its surface potential was mapped with a non-contact electrostatic voltmeter (ESVM) before and after illumination. Exposure to a $455~\mathrm{nm}$ LED, corresponding to a photon energy of $2.72~\mathrm{eV}$, produced a measurable reduction in surface potential, consistent with the detachment of surface-trapped electrons. The effect was reproducible across multiple samples and is consistent with reported electron binding energies of silica-based dielectrics. This study demonstrates that LEDs provide a practical, low-cost alternative to laser-stimulated photodetachment, offering new opportunities for probing charge dynamics in plasma-facing dielectric materials under realistic ambient conditions.

\noindent\makebox[\linewidth]{\rule{16.5cm}{1.5pt}}\\

\begin{multicols*}{2}

\section{Introduction}

The interaction between plasmas and non-conductive surfaces involves complex charge accumulation and dissipation that critically affect discharge stability and surface modification~\cite{Rossnagel1990,Bronold2020,Winter2012}. Insulating and semiconducting materials — such as silicon wafers~\cite{Nemschokmichal2018,Oehrlein2018,Marchack2021,Zhu2014,Hsiao2023}, dielectric barriers, or ceramics — are central to plasma-facing systems, where surface charging strongly influences performance~\cite{Demidov2002}. A key process is secondary electron emission (SEE), triggered by ions, electrons, or, which sustains or alters discharges in systems like dielectric barrier discharges (DBDs)~\cite{Brandenburg_2017}, capacitive plasmas, and space propulsion~\cite{Lai2011,Raitses2006}.  

SEE from charged particles has been widely studied~\cite{Horváth_2017,Wen2023}, but photon-driven processes~\cite{Iqbal_2023}, particularly photodetachment of electrons from dielectrics, have received less attention despite their importance in weakly ionized discharges. Photodetachment affects surface recombination, negative ion formation, and discharge transitions in systems with charge accumulation~\cite{AVPhelps_1999,Sheehan2013,Campanell2016,Ottaviano2019,Dunaevsky2003}. Laser-stimulated photodetachment (LSPD) has long been used to probe negative ions~\cite{Bacal2000} and, more recently, surface-bound electrons. Experiments on \ce{SiO2}, \ce{Al2O3}, and \ce{h-BN} showed material- and charge-dependent behavior that did not always match the electron affinity predictions~\cite{Ussenov2024}.  

LSPD studies also revealed plasma effects. For example, photodetachment from \ce{SiO2} electrodes in DBDs triggered glow–Townsend transitions, with binding energies estimated at 1.17--2.33\,eV compared to electron affinities of 0.91--1.3\,eV~\cite{Tschiersch_2017}. Discharge-generated photons were likewise predicted to release charges from alumina, initiating streamers~\cite{Guaitella2011}. Modeling and desorption experiments suggest binding energies below 3.5\,eV, in some cases near 1\,eV~\cite{YuBGolubovskii_2002,Li2008,Ambrico2009}. Collectively, these works confirm photodetachment as a plausible and significant plasma-surface mechanism~\cite{Shneider_2023,Stoffels1996,Staps_2022}.  

Building on this context, we employ photon-induced electron detachment (PIED)~\cite{Ussenov2024,brodribb_theory_1975}, which uses LEDs instead of lasers. LEDs provide steady, low-fluence, spectrally narrow illumination, making them attractive for probing trapped surface charges without inducing bulk photoemission. By comparison with LSPD, PIED offers complementary insights under conditions closer to practical plasma environments~\cite{Heinisch2021,Bronold2015}. Photons detach loosely bound surface electrons when their energy exceeds the surface electron affinity, often lower than the bulk work function, making detachment possible at relatively low photon energies.  

Most studies have used lasers under vacuum or low-pressure conditions. No systematic experiments have addressed photodetachment at atmospheric pressure using low-cost LED sources. This gap is significant for applications such as plasma processing, triboelectric charging, and aerospace systems. Here, we present the first demonstration of PIED at atmospheric pressure using an LED source, establishing a proof-of-concept for non-vacuum, application-relevant charge control. We apply PIED to plasma-charged display glass illuminated at 455\,nm (2.72\,eV), below the dielectric bandgap to avoid electron--hole pair generation. Our results show that even low-fluence LED photons induce measurable charge neutralization, highlighting PIED as a practical, non-invasive tool for probing and controlling surface charge at ambient conditions.  

\subsection{Photon-Induced Electron Detachment}

Photon-induced electron detachment (PIED) refers to the release of weakly bound electrons from dielectric surfaces when they absorb photons with sufficient energy to overcome their binding potential. Unlike conventional photoemission, which requires excitation of electrons from the bulk across the material’s band gap, PIED predominantly involves surface-trapped electrons that originate from plasma charging or related processes. These electrons are typically bound in shallow traps or image-potential states near the surface and can be detached at lower photon energies than those required for bulk emission.  

The condition for detachment follows directly from Einstein’s photoelectric relation~\cite{einstein1905erzeugung}:

\begin{equation}
    E_{\text{photon}} = h\nu = \frac{hc}{\lambda}
\end{equation}

where $\mathrm{E_{photon}}$ is the photon energy, $\mathrm{h}$ is Planck's constant, $\nu$ is the photon frequency, $\mathrm{c}$ is the speed of light, and $\lambda$ is the photon wavelength.

For detachment to occur, the photon energy must exceed the binding energy of the surface-trapped electron, often approximated by the surface electron affinity or trap depth:

\begin{equation}
    E_{\text{photon}} \geq E_{\text{bind}}
\end{equation}

Here, $\mathrm{E_{bind}}$ represents the minimum energy required to release a trapped electron into the surrounding medium. Since typical surface electron affinities of dielectric materials such as \ce{SiO_2} are in the range of $\mathrm{0.9 - 1.3 ~\,eV}$~\cite{Heinisch2021,Shlyakhov2019}, even relatively low-energy photons (e.g., visible light at $\mathrm{450 - 550 ~ nm}$, corresponding to $\mathrm{2.2 - 2.8 ~\,eV}$) may suffice to induce detachment.  

This framework highlights the difference between bulk photoemission and PIED: while the former requires photon energies above the work function ($\mathrm{3 - 5 ~\,eV}$ for many oxides), the latter can proceed at significantly lower thresholds. In this work, we demonstrate this by charging commercial display glass in a plasma environment and subsequently illuminating it with an LED source at $\mathrm{455 ~ nm}$ ($\mathrm{2.72 ~\,eV}$). The observed charge reduction confirms that photons of this energy are sufficient to detach surface-trapped electrons under atmospheric conditions.  

\subsection{Research goal}

The primary goal of this study is to demonstrate the feasibility of photon-induced electron detachment (PIED) from dielectric surfaces under low-energy, continuous-wave photon exposure. Specifically, we aim to:

\begin{itemize}
    \item Confirm that LEDs with photon energies below or near the work function can induce detachment of loosely bound surface electrons on plasma-charged dielectric substrates.
    \item Characterize the effect of PIED on the surface potential of commercial display glass by assessing the spatial extent and magnitude of charge neutralization.
    \item Provide a proof-of-concept that PIED can serve as a noninvasive method to probe and partially control surface charge distributions under atmospheric pressure conditions, which are highly relevant for advanced technological applications outside of vacuum environments.
    \item Lay the foundation for future studies extending PIED to other dielectric materials and more detailed quantitative analyses, including correlations with trap distributions and surface electron affinities.
\end{itemize}

Through this work, we aim to establish PIED as a complementary approach to traditional laser-stimulated photodetachment techniques, demonstrating its potential for operando monitoring and manipulation of surface charges in practical plasma-exposed systems.

\section{Experimental methods and setup}

\begin{figure*}[t]
    \centering
    \includegraphics[width=1\linewidth]{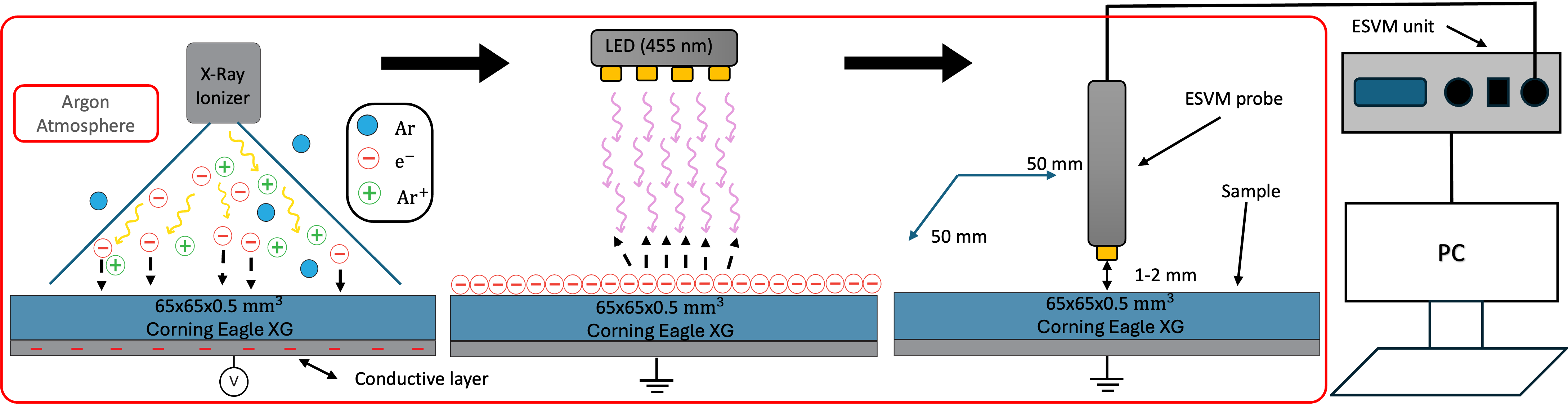}
    \caption{Schematic of the experimental setup and procedure. The display glass sample is mounted on a grounded metallic holder. Electrical contact is made to the conductive backside of the sample. The bias is postive while the x-ray ionizer is on, after ionization, the sample is grounded. The LED provides continuous illumination at 455~nm to induce photon-stimulated electron detachment. The ESVM probe scans the sample surface in a raster pattern.}
    \label{fig:setup}
\end{figure*}

The experimental configuration used in this study is illustrated in Fig.~\ref{fig:setup}. The setup is a modified version of the setup use in Ref. \cite{Limburg2024}. Commercially available display glass was selected as the dielectric substrate. Each sample was mounted on a grounded holder, with electrical contact made to the backside, which was coated with a thin chromium layer to ensure conductivity. Display glass is widely used in high-tech applications such as plasma processing, microelectronics, aerospace technologies, and triboelectric energy systems. The sample size, $65 \times 65 \times 0.5~\mathrm{mm^3}$, was chosen to accommodate the scanning area of the ESVM ($50 \times 50~\mathrm{mm^2}$) while avoiding edge effects. A conductive coating was applied to the backside to provide reliable electrical contact, and multiple samples of the same material were tested to verify reproducibility; consistent behavior was observed across all samples.

\subsection{ESVM Measurements}

\begin{figure}[H]
    \centering
    \includegraphics[width=1\linewidth]{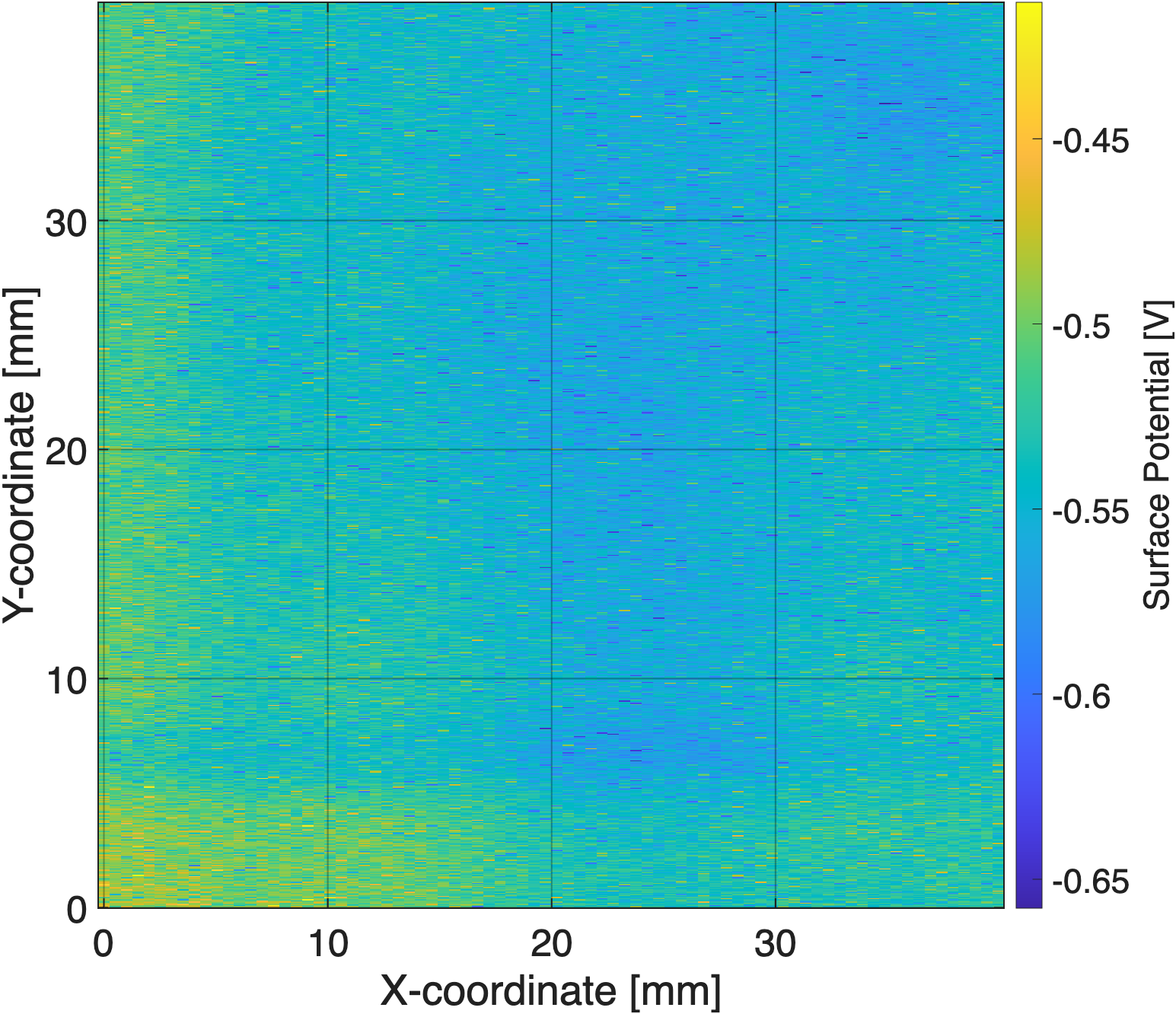}
    \caption{Baseline ESVM scan of the display glass sample. The sample is grounded and uncharged.}
    \label{fig:example_scan}
\end{figure}

Surface potential measurements were performed using a Trek Model 325 Electrostatic Voltmeter (ESVM) with a high-precision Trek PD1216P probe. While the non-contact ESVM probe measurement is not directly affected by the probe–surface distance \cite{noras2008}, the probe tip is positioned perpendicular to the substrate with a $1.0~ \pm 0.5 ~ \mathrm{mm}$ gap, as specified by the manufacturer.  A motorized X-Y translation stage was used to scan across the sample. The scanning area covered $50 \times 50~\mathrm{mm^2}$ and required approximately 30~minutes per scan. An example of a baseline scan for a grounded, uncharged sample is shown in Fig.~\ref{fig:example_scan}, showing a uniform surface potential close to 0\,V. This scan serves as a reference for subsequent charged and post-illumination measurements.

\begin{figure}[H]
    \centering
    \includegraphics[width=1\linewidth]{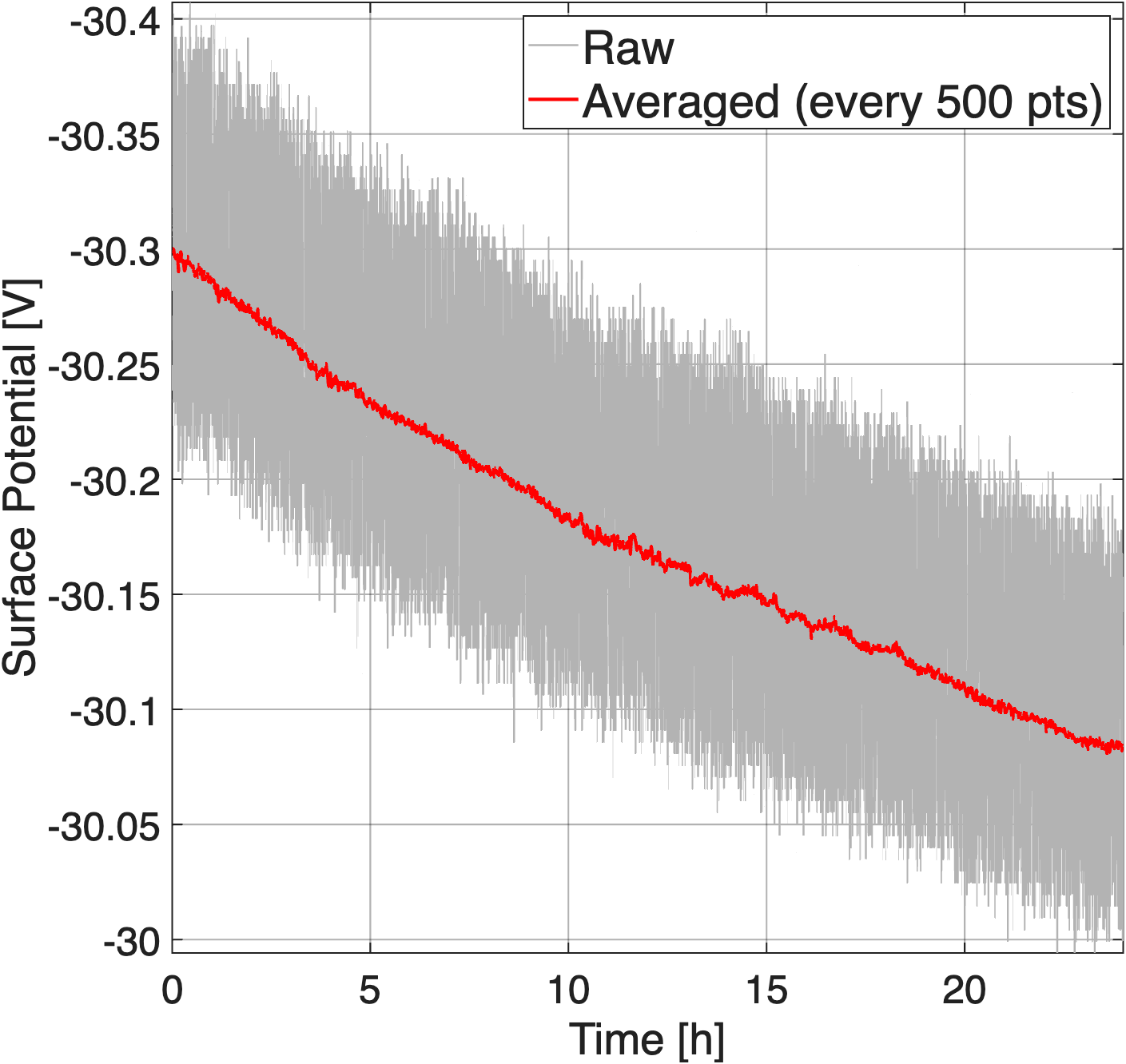}
    \caption{Long-term surface potential drift of a grounded sample. Measurements were performed under controlled conditions of 25$^\circ$C and 1\% relative humidity.}
    \label{fig:decay}
\end{figure}

Calibration was performed by applying known DC voltages to a reference aluminum plate of identical dimensions. To evaluate potential drift on the display glass, the sample was ionized under a positive bias. Over a period of 24 hours, a drift of approximately 0.2\,V was recorded, which is attributed to environmental fluctuations and gradual charge dissipation. This result confirms that instrumental contributions are negligible within the experimental timeframe. For the duration of the measurements (6 hours), the observed drift remains insignificant, as shown in Fig.~\ref{fig:decay}.

\subsection{Methods}

The experimental procedure consisted of sequential stages: sample cleaning, chamber preparation, surface charging, ESVM scanning, LED illumination, and final measurement. Samples were first cleaned with high-purity isopropyl alcohol and dried to minimize contamination that could affect charge trapping and surface potential readings.  

The chamber was purged with high-purity argon to create an inert atmosphere, displacing atmospheric gases and minimizing electron attachment to oxygen or moisture. Surface charging was achieved by applying a +30\,V bias to the backside of the sample while briefly (10~s) activating an X-ray ionizer. Electrons generated in argon were driven toward the front surface, where they became trapped in shallow surface states, creating a negative surface charge at the front-side of the sample, while positive ions are repelled by the positive bias of the sample backside. After charging, both bias and ionizer were turned off, and the sample was grounded to prevent further charge redistribution. The relevant ionization pathway is
\begin{equation}
\ce{Ar + \mathit{h\nu} \rightarrow Ar+ + e-}.
\end{equation}

To establish reference conditions, a baseline surface potential scan (“zero scan”) was performed before ionization, followed by a second scan after charging. Scans were conducted with the sample grounded to exclude external field effects.  

Subsequently, the charged surface was illuminated with a high-power LED (455~nm, 1445~mW output) using a beam collimator to produce a 10~mm diameter spot. The photon energy of the LED corresponds to 2.73~eV, exceeding the binding energy of electrons in shallow surface states of silica or alumina (0.9–1.3~eV) \cite{Heinisch2021,Shlyakhov2019}, but remaining below the bulk photoemission threshold. This ensures preferential detachment of surface-bound electrons:
\begin{equation}
\mathrm{e^-_{trapped} + \mathit{h\nu} \rightarrow e^-_{free}}.
\end{equation}

The detachment probability is qualitatively expressed as
\begin{equation}
\eta \propto \Phi_\gamma \, \sigma(E_\gamma),
\end{equation}
where $\Phi_\gamma$ is the photon flux, $\sigma(E_\gamma)$ the photodetachment cross section, and $E_\gamma$ is the energy of a single photon. For the present LED, the flux at the sample surface was
\begin{equation}
\Phi_\gamma = \frac{P}{E_\gamma A} \approx 3.3 \times 10^{18}~\mathrm{photons\,cm^{-2}\,s^{-1}},
\end{equation}
with $P = 1.4$~W and $A = 1~\mathrm{cm^2}$. This high flux, combined with a photon energy above the electron binding energy, ensures observable and reproducible photon-induced electron detachment (PIED).

Final ESVM scans quantified the reduction of surface potential and enabled spatial mapping of charge neutralization. All experiments were performed at 25$^\circ$C and 1\% relative humidity, and repeated on multiple samples, yielding consistent results.

\subsection{Error Analysis}

The DAQ was operated in $\pm 4$\,V, 14-bit differential mode, giving a Least Significant Bit of
\begin{align}
\Delta V_\mathrm{DAQ} &= \tfrac{8~\mathrm{V}}{2^{14}} = 488.3~\mu\mathrm{V}, \\
\Delta V_\mathrm{surf} &= 10 \Delta V_\mathrm{DAQ} = 4.883~\mathrm{mV},
\end{align}
with quantization noise
\begin{align}
U_\mathrm{quant} = \tfrac{\Delta V_\mathrm{surf}}{\sqrt{12}} \approx 1.41~\mathrm{mV}.
\end{align}

Other error contributions are
\begin{align}
U_\mathrm{DAQ,acc} &= 35.9~\mathrm{mV}, \quad
U_\mathrm{DAQ,noise} = 50.0~\mathrm{mV}, \\
U_\mathrm{ESVM,acc} &= 20.0~\mathrm{mV}, \quad
U_\mathrm{ESVM,noise} \le 1~\mathrm{mV}.
\end{align}

The total root-sum-square uncertainty is
\begin{align}
U_\text{total} \approx 65~\mathrm{mV},
\end{align}
which corresponds to 0.2\% at 30\,V, showing that measurements are determined by physical effects rather than instrumentation.

\section{Results and discussion}

\begin{figure}[H]
    \centering
    \begin{subfigure}{0.48\textwidth}
        \centering
        \includegraphics[width=\linewidth]{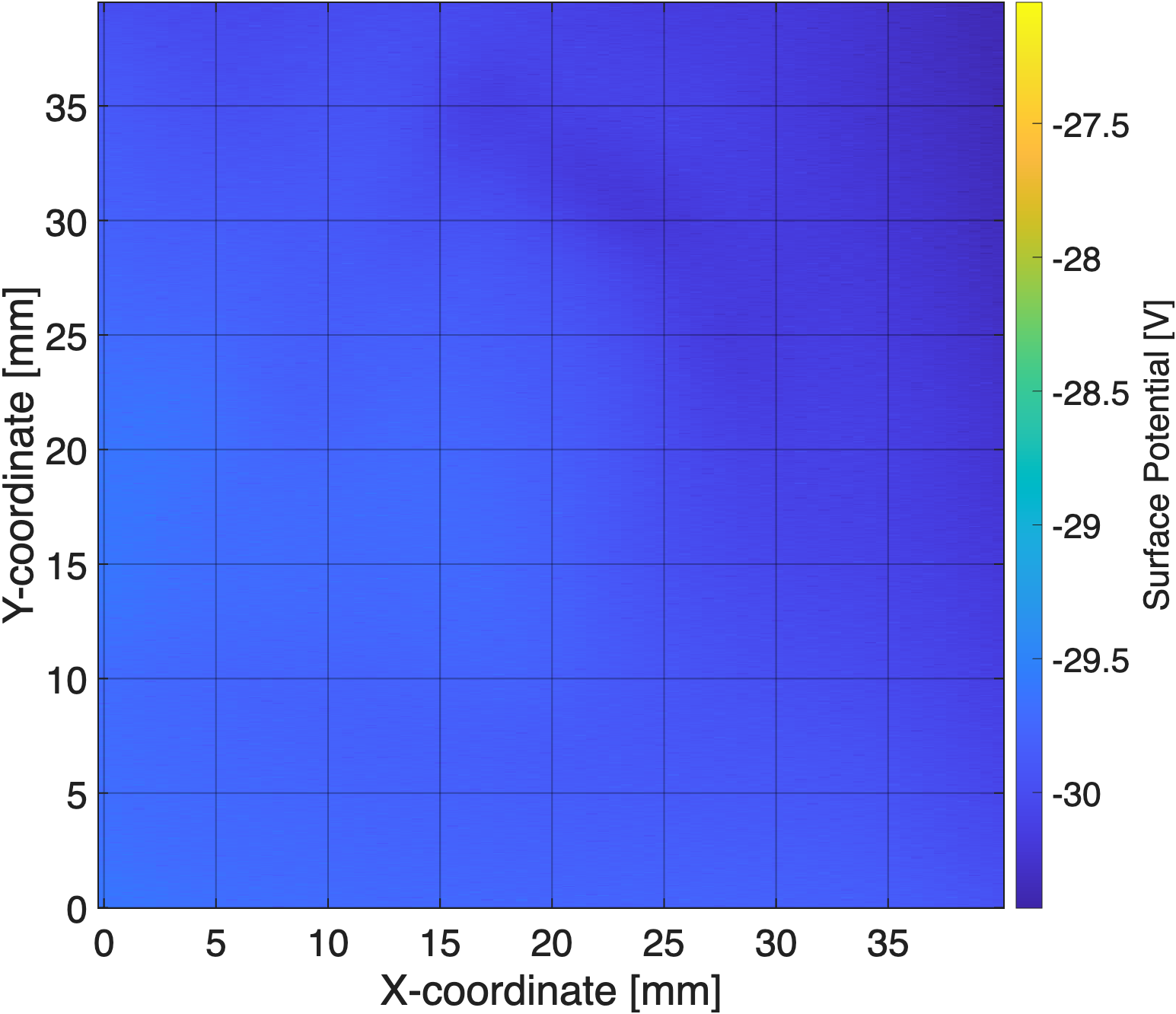}
        \caption{Surface potential scan of the display glass sample immediately after charge deposition ($\mathrm{t=0}$).}
        \label{fig:before}
    \end{subfigure}
    \hfill
    \begin{subfigure}{0.48\textwidth}
        \centering
        \includegraphics[width=\linewidth]{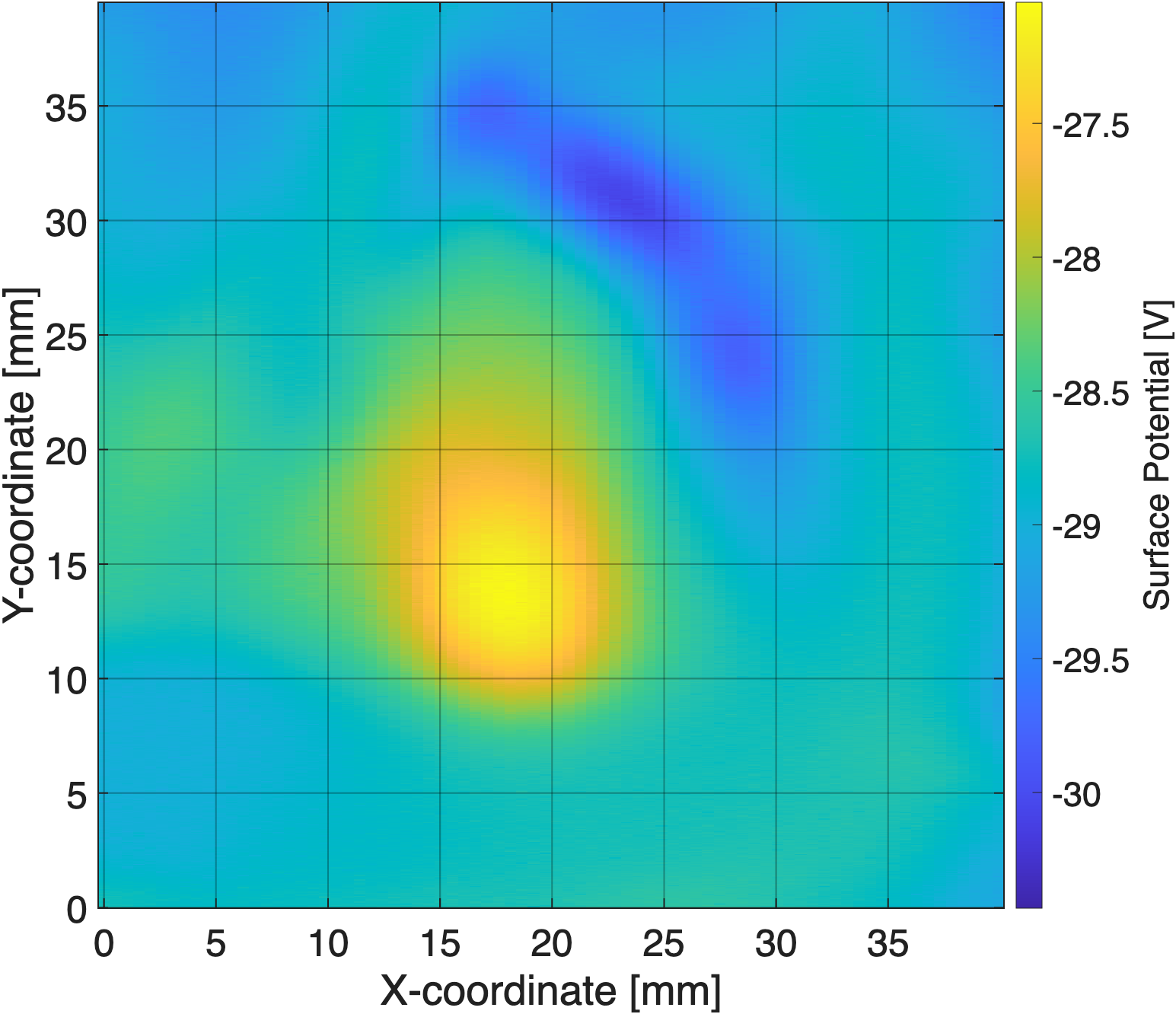}
        \caption{Surface potential scan of the same sample after five hours of LED irradiation.}
        \label{fig:after}
    \end{subfigure}
    
    \caption{Comparison of ESVM scans of the display glass sample before and after LED exposure, illustrating the impact of photon-induced electron detachment on surface charge distribution.}
    \label{fig:scans}
\end{figure}

Fig.~\ref{fig:scans} presents ESVM surface potential scans of a negatively charged display glass sample immediately after charge deposition ($\mathrm{t = 0}$, Fig.~\ref{fig:before}) and after five hours of continuous LED irradiation (Fig.~\ref{fig:after}) using the same color scale. A qualitative comparison of the two scans indicates that light exposure has had a measurable effect on the surface charge distribution. In particular, the initially homogeneous negative potential weakens after irradiation, with the localized regions exhibiting partial neutralization.  

\begin{figure}[H]
    \centering
    \includegraphics[width=1\linewidth]{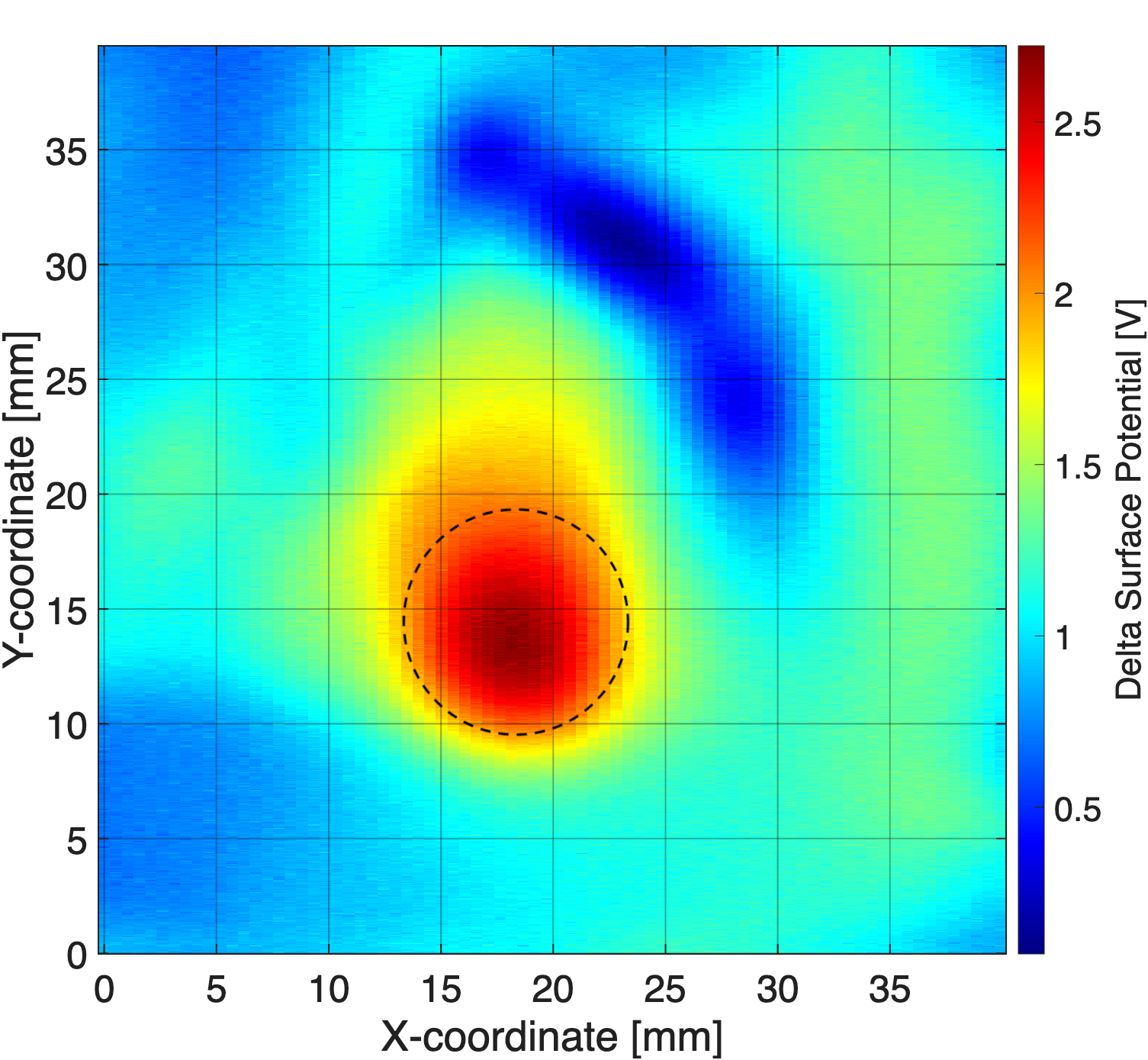}
    \caption{Surface-potential difference map ($\Delta$) between pre- and post-illumination scans, showing the localized region of photon-induced electron detachment.}
    \label{fig:delta}
\end{figure}

To more clearly visualize the impact of photon exposure, Fig.~\ref{fig:delta} displays the difference between the two scans shown in Fig.~\ref{fig:scans}. A localized bright region is observed at the center of the sample, corresponding to the illuminated spot where photodetachment predominantly occurred. In this region, the maximum reduction in surface potential reaches approximately $\mathrm{2.5\,V}$. Surrounding this focal point, a broader zone exhibits a moderate decrease in surface potential due to the finite divergence of the LED beam, which irradiates regions beyond the nominal illumination spot. This spatial profile is consistent with the expected photon-flux distribution and confirms that the measured response is directly attributable to photon-induced electron detachment.

\begin{figure}[H]
    \centering
    \begin{subfigure}{0.48\textwidth}
        \centering
        \includegraphics[width=\linewidth]{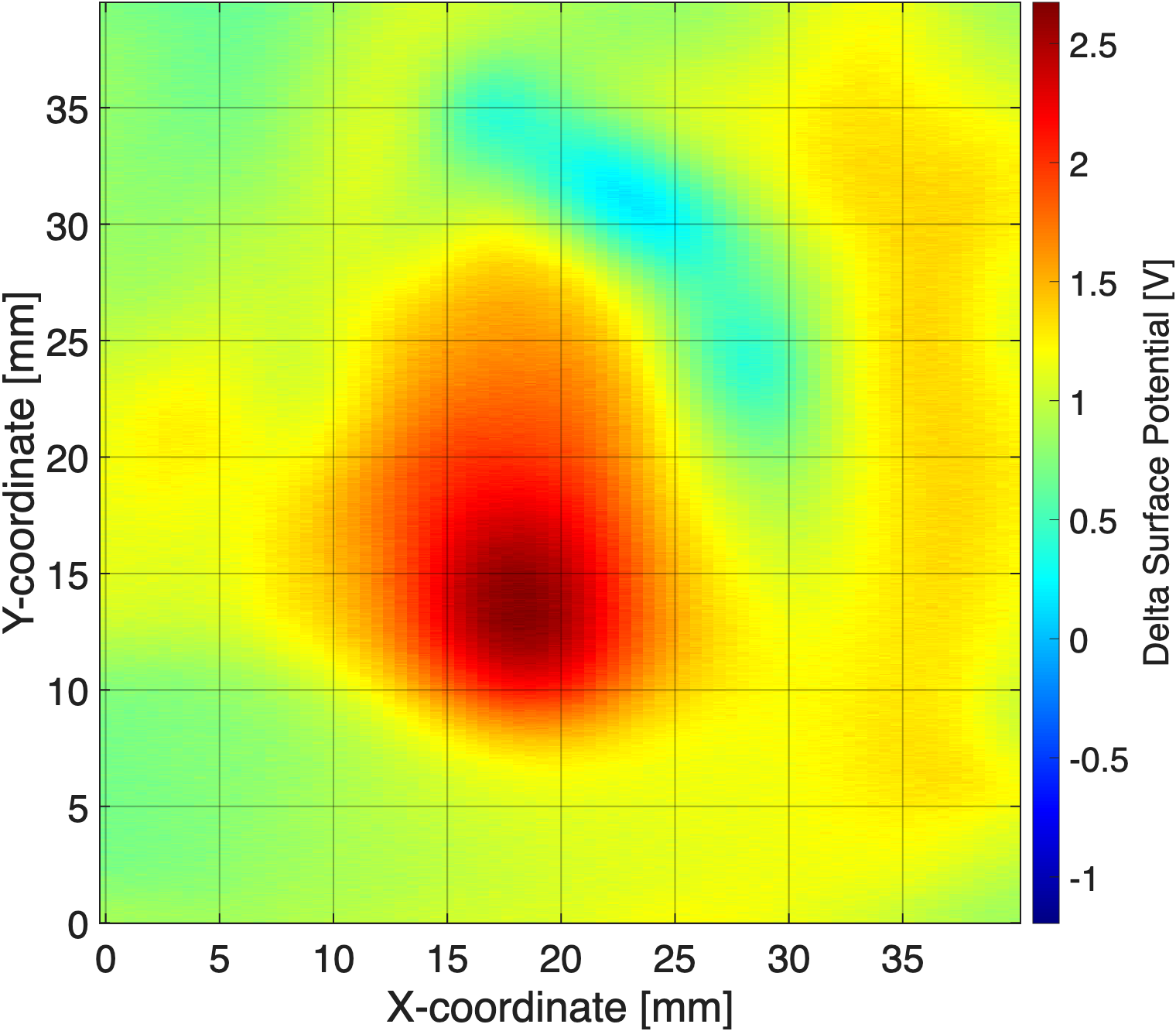}
        \label{fig:delta2}
    \end{subfigure}
    \hfill
    \begin{subfigure}{0.48\textwidth}
        \centering
        \includegraphics[width=\linewidth]{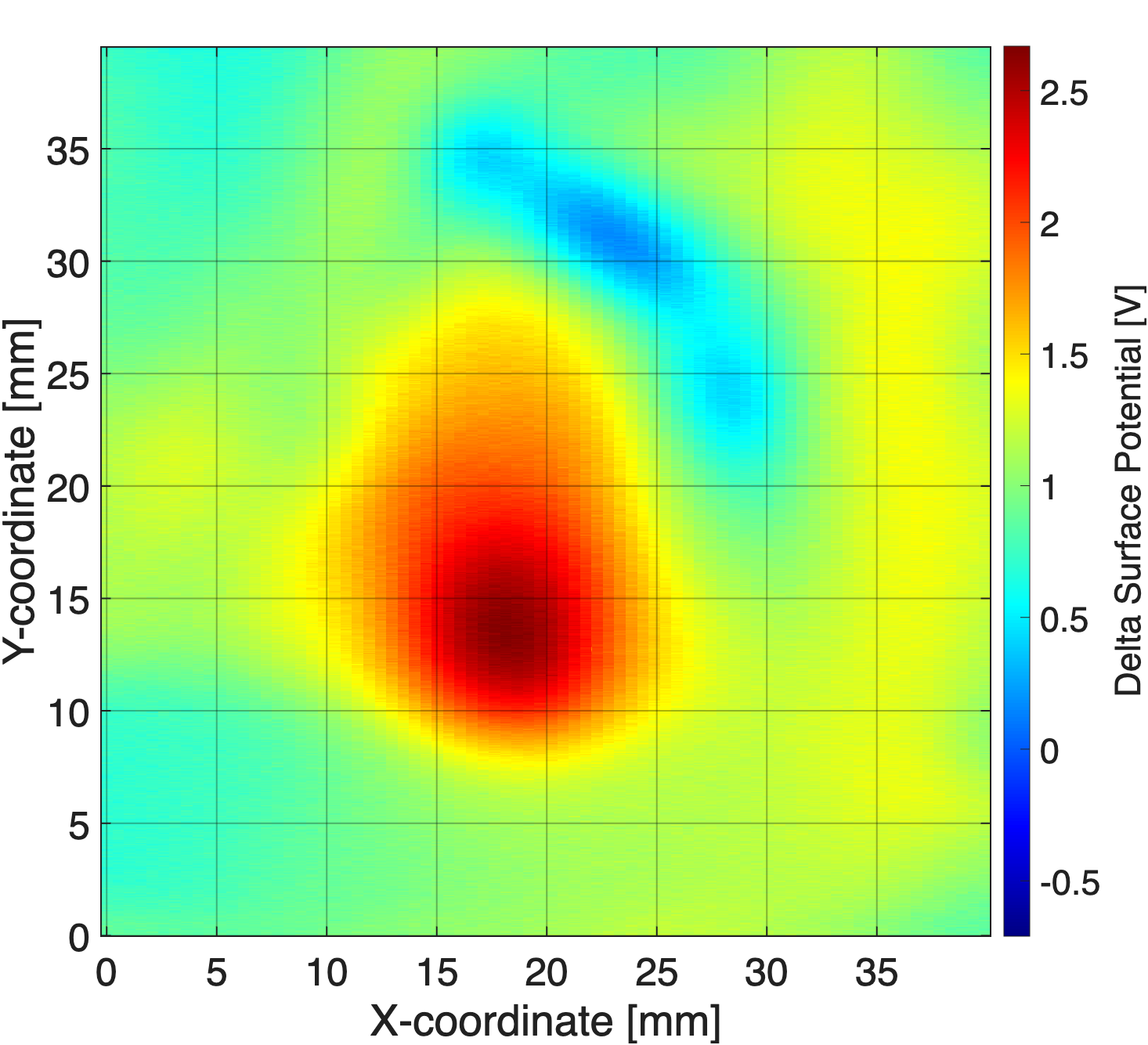}
        \label{fig:delta5}
    \end{subfigure}
    
    \caption{Additional difference maps ($\Delta$) demonstrating repeatability of the photodetachment response on the same sample. Each measurement was performed after cleaning the sample and recharging it under identical conditions.}
    \label{fig:deltas}
\end{figure}

Figure~\ref{fig:deltas} presents two additional $\Delta$-maps acquired on the same sample under the same charging and illumination conditions. The sample was cleaned before each measurement to ensure comparable initial states; this cleaning process also discharges the sample. Both maps reproduce the characteristic central reduction in surface potential and exhibit similar spatial distributions and magnitudes of charge removal. These results confirm that the observed photodetachment signal is repeatable and is not an artifact of a particular scan, charging event, or sample history.

\begin{figure}[H]
    \centering
    \includegraphics[width=1\linewidth]{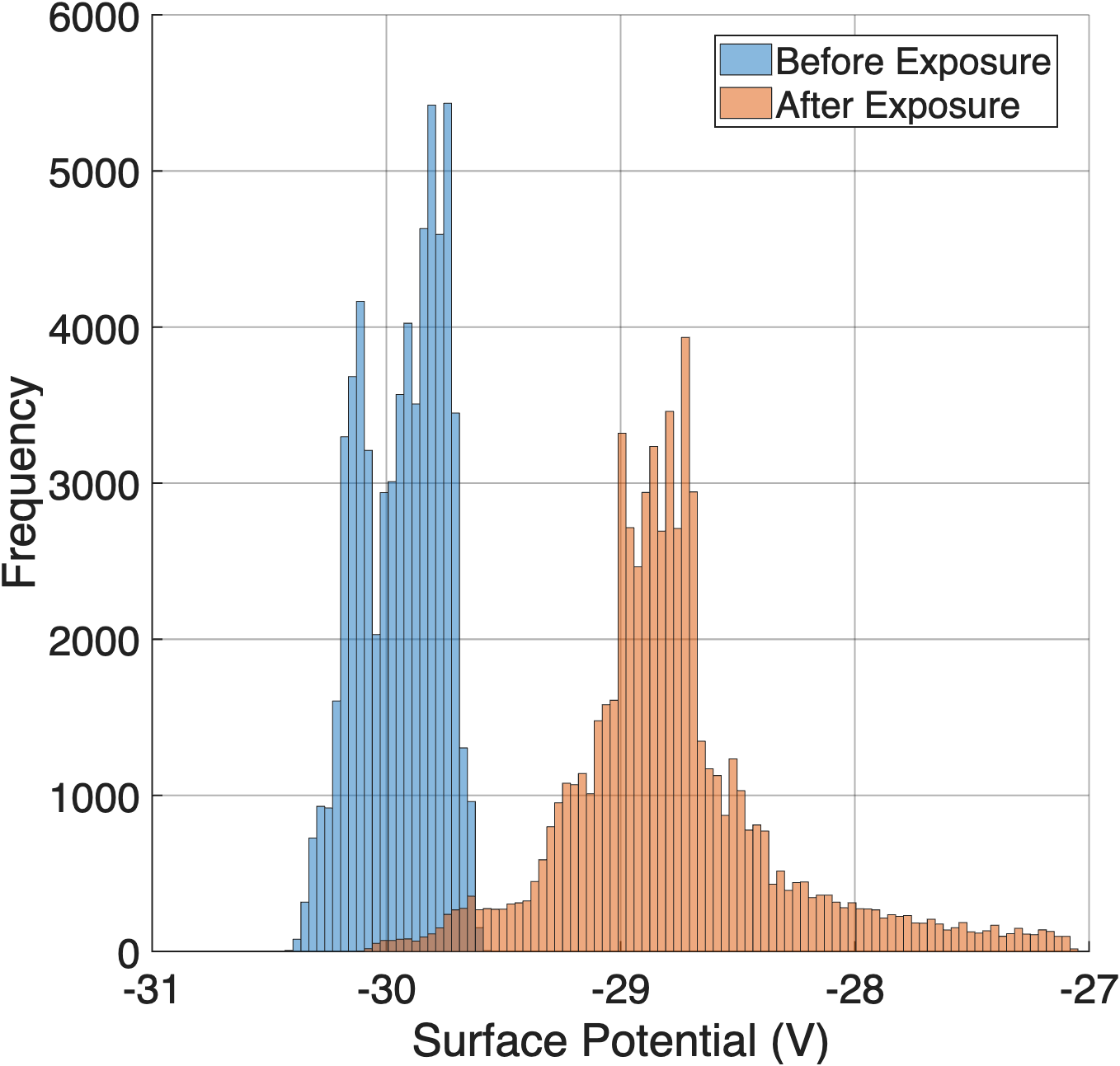}
    \caption{Histograms of surface potential values before (blue) and after (orange) LED irradiation.}
    \label{fig:histogram}
\end{figure}

The statistical distributions of the surface potential values before and after LED irradiation are shown in Fig.~\ref{fig:histogram}. Before illumination, the potential distribution is sharply centered around $\mathrm{-30\,V}$, indicating a uniform surface charge state throughout the sample. After exposure, the peak of the distribution shifts towards less negative values, approximately $\mathrm{-29\,V}$, accompanied by a noticeable broadening of the histogram. This broadening reflects the spatial spread of the photodetachment effect caused by the imperfect confinement of the LED illumination. Importantly, the shift in the histogram peak provides quantitative confirmation that a fraction of the trapped surface electrons were released under photon exposure, reducing the net surface potential.  

\begin{figure}[H]
    \centering
    \begin{subfigure}{0.48\textwidth}
        \centering
        \includegraphics[width=\linewidth]{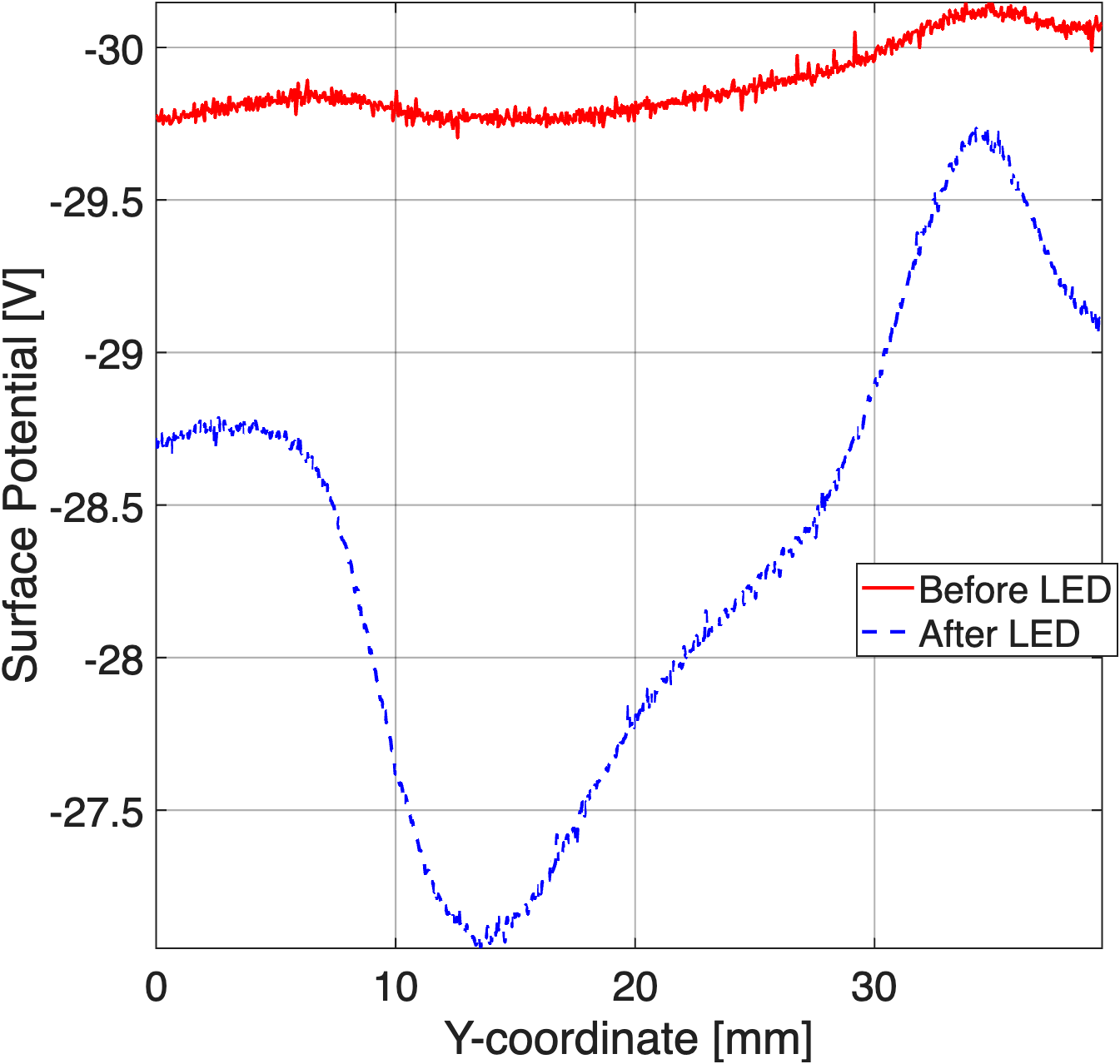}
        \label{fig:line_x}
    \end{subfigure}
    \hfill
    \begin{subfigure}{0.48\textwidth}
        \centering
        \includegraphics[width=\linewidth]{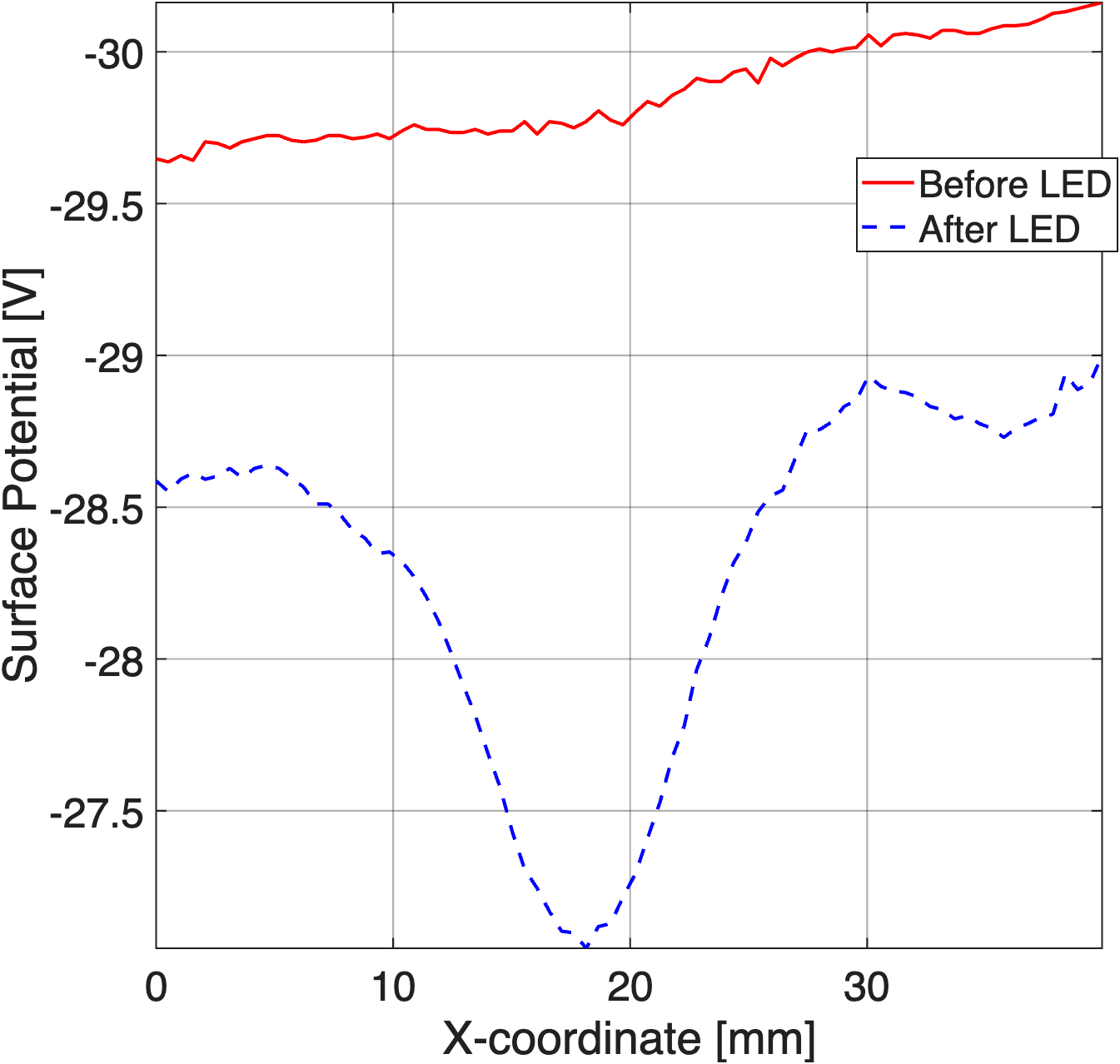}
        \label{fig:line_y}
    \end{subfigure}
    
    \caption{Line profiles of the surface potential before and after light exposure: (a) along the x-direction and (b) along the y-direction.}
    \label{fig:lines}
\end{figure}

To further examine the spatial dependence of photodetachment, Fig.~\ref{fig:lines} presents line profiles taken across the minimum potential regions along the x- and y-directions of the scans. In both orientations, a distinct decrease in surface potential is visible in the illuminated zone. The average reduction is on the order of $\mathrm{1\,V}$, with the most pronounced decrease reaching $\mathrm{2.5\,V}$. These line profiles corroborate the two-dimensional maps, confirming that the LED irradiation effectively reduced the surface potential in a localized manner, with a gradient extending outward due to light spreading. The anisotropy observed in the x- and y-directions also reflects the non-ideal focusing of the LED spot, highlighting the importance of beam shaping in future experiments.  

Together, these results demonstrate that low-energy photons from the LED are capable of inducing measurable electron detachment from negatively charged dielectric surfaces. The effect is spatially localized but extends beyond the directly illuminated region as a result of beam divergence and scattering. The observed potential decrease of up to $\mathrm{2.5\,V}$ provides quantitative evidence of partial charge neutralization, supporting the hypothesis that controlled photon exposure can be used to actively modulate surface charge densities on insulating materials.  

A comparable nonlinear reduction in surface charge decay rates has also been reported in other contexts, including natural charge dissipation~\cite{kindersberger2008}, photon-stimulated decay~\cite{Lin2019}, and thermally driven relaxation processes~\cite{Lin2019b}. These similarities suggest that the underlying dynamics of charge removal is governed not only by external excitation but also by intrinsic material properties. Consequently, the effective detachment energy can vary significantly even for nominally identical materials, depending on their physicochemical characteristics, surface treatments, and preparation methods~\cite{Giordano2007,sedlacek2016,Buonocore2021}.

Importantly, attributing a single binding energy to the photodetachment process neglects the role of electronic traps present on dielectric surfaces. Such traps, introduced by structural defects, dangling bonds, or adsorbed species, create localized states within the band gap below the conduction band minimum~\cite{Strand_2018}. In amorphous materials such as SiO$_2$, the high degree of structural disorder further promotes the formation of deep charge traps~\cite{sedlacek2016,Kimmel_2009}. These trap states are likely to dominate the observed photodetachment behavior, as electrons occupying shallower traps can be released under photon exposure, while those bound in deeper states remain localized.  

More broadly, these findings highlight the potential of photon-induced electron detachment as a diagnostic and mitigation tool for surface charging in plasma-facing and dielectric materials. Although the present study demonstrates proof-of-principle using continuous LED exposure, future work could explore the role of wavelength, photon flux, and pulsed illumination in tailoring the efficiency of charge removal. Such control could have practical applications in minimizing charge accumulation during plasma processing, preventing dielectric breakdown, or mitigating unwanted electrostatic effects in aerospace and microelectronic systems.

\section{Conclusion and Outlook}

The results presented in this work provide fundamental evidence that photon-induced electron detachment (PIED) can be realized using light-emitting diodes (LEDs) under atmospheric pressure conditions. By employing electrostatic voltmeter (ESVM) surface potential mapping on negatively charged display glass samples, a measurable reduction in surface potential was observed after several hours of continuous LED irradiation. The comparison between pre- and post-exposure scans clearly demonstrates that low-energy photons are capable of releasing surplus electrons from dielectric surfaces, even in the absence of vacuum conditions or high-intensity laser sources. This finding establishes a proof-of-principle for PIED using cost-effective, robust, and widely available light sources.

The spatially resolved measurements further confirmed that the strongest reduction in surface potential occurred in the directly illuminated region, where the photon flux was highest, with a maximum decrease of approximately 2.5\,V. Beyond this localized region, smaller but non-negligible reductions were also observed, consistent with the finite divergence of the LED beam and the scattering of light across the sample surface. Histogram analysis of the surface potential distributions reinforced these conclusions, showing a clear shift of the potential distribution towards less negative values and a broadening of the spread after irradiation. Together, these results demonstrate both the local and global influence of photon exposure on charge dynamics in dielectric materials.

Although the present study focused on a single dielectric material (commercial display glass) and relied on before-and-after scans to capture the net effect of light exposure, the outcomes provide a strong foundation for future investigations. Several avenues of research emerge from this proof-of-concept demonstration. First, systematic studies on a broader range of dielectric substrates, particularly materials with differing electron affinities, would enable quantitative correlations between material properties and PIED yield. Second, experiments with LEDs of varying wavelengths would help clarify the role of photon energy and its relation to electron binding energies at the surface. Third, time-resolved ESVM or current-based measurements could provide dynamic information on the rate and efficiency of charge release, bridging the gap between steady-state observations and transient electron emission processes. Finally, direct comparisons between LED-based PIED and traditional laser-stimulated photodetachment (LSPD) would provide valuable benchmarks for assessing the advantages and limitations of each approach.

In conclusion, this paper demonstrates the feasibility of using LED-based PIED as a diagnostic and potentially practical technique for controlling surface charging in dielectric materials at atmospheric pressure. Beyond its immediate relevance to fundamental studies of surface charge dynamics, the method may find future application in plasma processing, microelectronics, triboelectric systems, and spacecraft charging mitigation, where non-destructive and controllable charge management is of critical importance. The results reported here represent an initial but significant step towards a broader understanding and utilization of photon-induced electron detachment in technologically relevant environments.

\section{References}

\printbibliography[heading=none]

\end{multicols*}

\end{document}